\documentclass[onecolumn,letterpaper]{ibmresearch}

\usepackage{amsmath,amssymb,amsfonts,amsopn}
\usepackage{booktabs}

\usepackage{polyglossia}
\setdefaultlanguage[variant=british]{english}

\makeatletter
\usepackage{pdftexcmds}
\ifnum\pdf@shellescape>\z@
  \usepackage{minted}
\else
  \usepackage{fvextra}
  \define@key{FV}{linenos}[true]{\setkeys{FV}{numbers=left}}
  \fvset{breaklines=true}
  \newenvironment{minted}[2][]{\VerbatimEnvironment\begin{Verbatim}[#1]}{\end{Verbatim}}
\fi
\makeatother
\usepackage{csquotes}

\usepackage{caption}
\usepackage{graphicx}
\graphicspath{ {./images/} }

\usepackage{subcaption}

\usepackage[table,xcdraw]{xcolor}

\usepackage{multirow}
\usepackage{float}

\usepackage{wrapfig}

\usepackage{pdfpages}
\usepackage[dvipsnames]{xcolor}
\usepackage{siunitx}
\usepackage[toc,page]{appendix}
\usepackage{xspace}

\usepackage{acro}

\DeclareAcronym{tla}{
  short = TLA,
  long  = three letter acronym
}

\DeclareAcronym{ea}{
  short = EA,
  long  = example acronym
}

\DeclareAcronym{aa}{
  short = AA,
  long  = another acronym
}

\DeclareAcronym{lrp}{
  short = LRP,
  long = {layer-wise relevance propagation}
}

\newcommand{\residentpct}{\emph{resident\_\allowbreak sessions\_\allowbreak percent}\xspace}
\newcommand{\totalsessions}{\emph{total\_\allowbreak sessions}\xspace}
\newcommand{\contextlength}{\emph{context\_\allowbreak length}\xspace}
\newcommand{\tokensize}{\emph{token\_\allowbreak size}\xspace}
\newcommand{\storageload}{\emph{storage\_\allowbreak load}\xspace}

\usepackage[
  style=authoryear,
  maxcitenames=2,
  maxbibnames=10,
  backend=biber,
  ]{biblatex}

\author[1]{Jonathan Terner}
\author[1]{Lei Pan}
\author[1]{Vasily Tarasov}
\author[1]{Radu Stoica}
\author[1]{Animesh Trivedi}
\affiliation{1}{IBM Research}

\correspondingauthor{Vasily Tarasov}{vtarasov@us.ibm.com}

\usepackage{mwe}
\usepackage{lipsum}

\title{Building Agentic Inference Platforms: The Case for Storage}

\date{\today}

\begin{document}
\begin{abstract}
    Agentic workloads have changed the memory profile of LLM inference: sessions persist across many turns and spend much of their wall-clock time waiting on tool calls and human input.
    The key-value state of a session that is not actively generating still has to be retained, and that working set can exceed the aggregate HBM and DRAM of the GPU fleet serving it.
    Scaling that capacity by adding GPU servers ties a memory problem to an accelerator purchase.
    A storage tier breaks that coupling, and a distributed one scales capacity and bandwidth without touching the compute footprint.
    This allows an existing fleet of GPU servers to better serve their existing load by eliminating redundant KV Cache prefills.
    We develop a first-order capacity model for agentic inference and analyze upper and lower bounds on the storage performance such a deployment can usefully leverage.
    We conclude that an external shared tier for inference state such as KV Cache, with capacity that scales independently of compute, belongs in inference platform design as a first-class resource.
\end{abstract}

\maketitle

\section{Motivation and Scope}

No established guidance exists for sizing a storage tier against agentic inference workloads.
The per-accelerator throughput in NVIDIA's partner reference architectures, published as recently as 2025, is sized for training and general-purpose AI serving \autocite{ess_reference}.

AI platform designers may ask the following questions of storage: Do I need storage beyond DRAM, and if so how much?
How fast does that storage need to be?
How do workload characteristics affect bandwidth capacity and requirements?
What other properties of storage benefit agentic workloads?
This analysis is aimed at these questions, and at the architects and administrators who specify and operate inference infrastructure.

We claim two primary findings.
The first is that a fleet sized to hold the sessions actively generating tokens reaches only 8\% to 31\% of the state its full session population requires, which leaves the remainder to a tier beyond DRAM.
The second is that the per-accelerator read throughput current reference architectures allot sits roughly four times below what such a fleet could draw on.



\section{Background: Evolving Workloads and Storage Dependency}


\subsection{How LLM Inference Works}

A large language model (LLM) reads and writes text as \emph{tokens}, units of data processed by AI models during training and inference.
To serve requests, an \emph{inference engine} such as vLLM \autocite{paged_attention} or SGLang \autocite{sglang} loads the model's \emph{weights}, the fixed parameters learned during training, into the GPU's high-bandwidth memory (HBM), and runs every request in two phases: prefill and decode.
In the \emph{prefill} phase the engine reads the entire input (system prompt, conversation history, retrieved documents, tool output) and processes all of its tokens in one parallel pass.

The prefill step is a bottleneck in LLM inference and scales quadratically with input size for traditional dense attention models.
It is limited by the GPU processing power, and its duration sets the \emph{time to first token} (TTFT) that measures how long the inference engine takes to generate the first output token after a request is received.
In the \emph{decode} phase, the engine typically generates one new output token per scheduler step.
Each step requires access to the entire request context, including both the original input tokens and all previously generated output tokens so far. 
Decode is limited by GPU's memory bandwidth rather than by compute power.

During the prefill phase, a pair of tensors, a \emph{key} and a \emph{value}, are generated for each layer in the LLM model. 
The key-value tensors, i.e., KV, are used in the decode phase to efficiently generate output tokens.
Instead of recomputing these vectors at every decode step from the start, inference platform designers realized that they could cache Key and Value weights of previous tokens to produce new token state without recomputing old state, transforming this calculation from quadratic to linear in the input sequence size. This cache is called KV Cache. It is a cache because a GPU can always recompute a lost cache (if deleted due to memory pressure). KV entries are large: depending on the model, one token occupies tens to hundreds of kilobytes, so a single long context occupies gigabytes to tens of gigabytes. An interesting property of KV Cache is that for a given sequence of tokens in the input, the content of a KV Cache will be the same. Hence, KV Caches can be shared across different prompts if certain prefix length of their input matches, thus letting GPU skip recomputation of the KV Cache for a second prompt, and delivering lower TTFT (derisable). This kind of KV Cache caching and sharing across different requests is called \textit{Prefix} Caching. Naturally, with such sharing, access speed to the KV Cache across a fleet of distributed GPUs becomes a critical factor.   

Recently, innovations in model design reduce prefill computations below quadratic cost in the sequence length: hybrid architectures replace most attention layers with linear-time state layers, and DeepSeek Sparse Attention restricts each query to a fixed number of selected tokens \autocite{DSA}.
Neither removes the need to retain state between turns; sparse attention in particular must keep the full KV Cache available for selection.
In a hybrid model, the recurrent state cannot be truncated to an arbitrary prefix boundary.
However, this does not make storing state less important: the remaining attention layers still produce a KV Cache that grows with context length, and because a recurrent state is valid only at the exact token position where it was saved, a request can resume only from a saved checkpoint; otherwise the prefill must be recomputed from the start \autocite{marconi}. In summary, there is a complex interplay between compute-storage tradeoff in serving models where a variety of states are generated (KV Caches, SSM checkpoints) and consumed. The size of these states can reach sizable amounts, and there is an opportunity for storage solutions to store and manage these states as a first-class data across the distributed inference platfroms.  

Additional terms used in the rest of this paper are summarized below.
\begin{description}
  \item[Prefix caching] Reuse of stored KV entries when a request starts with a sequence of prefix tokens already processed in the context of another past request, so that only the unseen suffix of the input is prefilled.
  \item[Mixture of experts (MoE)] A model whose feed-forward layers hold many expert sub-networks, of which a router selects a few per token \autocite{moe_sparsely_gated, switch_transformer}. Every expert's weights occupy HBM, while each token is processed by only the selected ones, so the computation a token costs is a fraction of what the parameter count implies.
  \item[Continuous batching] Running the decode steps of many requests together, admitting and retiring requests at every step \autocite{orca_serving}. How many requests fit in a batch is bounded by how much KV Cache fits in HBM.
  \item[Chunked prefill] Splitting a long prefill across scheduler steps so that it shares accelerators with the decode steps of other requests rather than starving them. Enabled by default in vLLM and SGLang.
  \item[KV offloading] Moving KV blocks out of HBM to CPU DRAM, local SSD, or networked storage, and loading them back on a later hit, for example through LMCache \autocite{lmcache} or vLLM's tiered offloading \autocite{vllm_offload_blog}.
  \item[Recomputation] The alternative to a hit: running prefill again on tokens whose KV entries are not available.
  \item[Workload] A workload is the aggregate consumption of processor, memory, storage, and network resources when a model runs live in production.
  \item[Trace] A trace is a detailed, step-by-step timeline or graph that captures everything the software and hardware do during an inference request.
\end{description}

\subsection{Chat versus Agentic Workloads}

Workloads have evolved from stateless chat sessions to document question answering over retrieved data (RAG) to many-turn autonomous agentic execution.
The common trend is growing context length and model runtime state: before generating, each turn must complete a context-rich but computationally expensive prefill over long system prompts, past history, external data, and tool output.

In a \emph{chat} workload a person types a message, the model answers, and the person reads the answer before typing again.
Prompts are short and conversations are brief.
Production traces from two Azure services show median prompts of 1,020 tokens and median outputs of 129 tokens for conversation, and 1,500 and 13 for coding assistance \autocite{splitwise}.
In BurstGPT, 10.31 million requests to Azure OpenAI services over 213 days, more than 35\% of conversations end after a single request \autocite{burstgpt}.
At Alibaba's cloud, even an infinite KV Cache would reach only a 62\% hit rate on consumer chat traffic, 80\% of reuses arrive within ten minutes, and a cache about twice the size of per-GPU HBM approaches the ideal hit rate for API traffic \autocite{kvcache_wild}.
Chat KV state is therefore modest in size and short-lived.

On the other hand, in an \emph{agentic} workload the model works toward a goal by calling tools, such as reading files, running tests, or searching the web, in a loop.
Each tool result is appended to the context and the model is called again, so one user request triggers many model calls, each of which resends the whole, growing context. This interaction with a model to solve a particular problem is called a trajectory (or a session). An agent can do many parallel tool calls, interaction with external MCP servers, mixed with LLM interaction -- out of which only the last one actively uses the GPU. While an agent is executing tool or MCP calls, its KV Cache may just sit idle in the GPU HBM in an anticipation of next LLM call from the agent. The overall design of a trajectory looks like a Direct Acyclic Graph (DAG) where a node represents an \textit{turn}/decision/action an agent takes for which it inherits the input plus output prompts of all its parent as an input prompt for itself. 
To illustrate the properties of agentic workloads, we analyzed agent trajectories on SWE-bench \autocite{swebench},
which contain traces of agents performing software engineering tasks such as simple bug fixing on real-world GitHub projects.
The analysis of agentic workloads is particularly notable for their memory demands due to three important caching-related properties:

\begin{itemize}
    \item First, agentic workload exhibit high levels of prefix reuse (occurs naturally due to the constant appending nature of prompts), and large prefill-to-decode token ratios, making them highly cacheable. 
    Our analysis found approximately 90\% prefix matching across turns and prefill-to-decode token ratios ranging from 70:1 to 200:1. 
    
    \item Second, these trajectories consist of many turns (typically 50 to 100) and large context sizes, ranging from 200,000 to 2 million tokens per trajectory. As a result, even a modest number of concurrent trajectories can quickly exhaust available HBM capacity.

    \item Third, agentic workloads exhibit long execution durations and extended memory residency. 
    Active agent execution often lasts from roughly 100 seconds to many minutes, but the corresponding session state may persist for hours or days.
    Passively storing KV Caches for agents that are not actively computing on the GPU wastes HBM capacity and can reduce accelerator utilization.

\end{itemize}

Notably, popularly used agentic benchmarks such as SWE-bench,  represent relatively simple agentic workloads. 
We therefore expect memory demands to be even greater in real-world deployments, where task complexity is higher and context accumulation is more substantial.
We also believe that KV Cache residency times will be significantly longer in production scenarios, where intra-turn delays are often dominated by tool execution and human feedback latency, both of which are variable and difficult to predict.

\subsection{Why a Storage Tier}

Agentic workloads fundamentally decouple compute demand from memory capacity requirements.
While only a fraction of active agent sessions are executing GPU operations at any given moment, the accumulated KV state for every in-flight session must be preserved across multi-turn interactions.
GPU High-Bandwidth Memory (HBM) is scarce, expensive, and optimized for compute throughput rather than bulk state retention, causing it to saturate rapidly under concurrent agent traffic.
Host DRAM provides a secondary buffer, but socket and board-level limits constrain its maximum capacity per node, making it cost-prohibitive to scale DRAM alone to retain gigabytes of context per session across hours or days of execution.
Consequently, supporting large-scale agentic inference requires an external, persistent storage tier (such as NVMe flash) that decouples state capacity from accelerator memory.

The economic and operational case for a storage tier stems directly from the long-tailed idleness inherent in agentic workflows.
Trace analyses of interactive and agentic workloads reveal that intra-turn delays---dominated by tool execution, sandbox environments, and human feedback---frequently extend from minutes to hours~\autocite{tracelab}.
Pinning inactive KV caches in HBM or DRAM wastes memory bandwidth and starves active requests, directly lowering overall GPU utilization.
Conversely, evicting idle sessions and recomputing their full prefix on every subsequent turn incurs severe Time-to-First-Token (TTFT) penalties and consumes expensive GPU prefill compute.
Offloading dormant KV cache blocks to a high-capacity storage tier resolves this trade-off, converting expensive GPU recomputation into cost-effective I/O restoration whenever retrieving context from storage is faster and cheaper than recalculating it.

A growing body of systems research explores how to manage this tension between memory pinning, eviction, and tiering across agent turns.
To avoid recomputation overheads during brief tool invocations, systems such as Continuum~\autocite{continuum} opportunistically pin an agent's KV state in HBM for a calculated time-to-live before evicting it.
However, because agentic tool execution and human pauses often exceed what scarce accelerator memory can hold, pure memory pinning quickly encounters capacity limits.
To alleviate this pressure, engines such as MORI~\autocite{mori} rank session idleness to selectively offload dormant state to host DRAM, while serving frameworks such as vLLM~\autocite{vllm_offload_blog} and NVIDIA Dynamo~\autocite{nvidia_dynamo} incorporate multi-tier offloading across GPU memory, host memory, and storage devices.

Scaling beyond a single server introduces further opportunities and challenges around KV cache sharing and memory pooling across the cluster.
In multi-agent settings where multiple sub-agents collaborate over shared documents and instructions, frameworks such as KVFlow~\autocite{kvflow}, TokenDance~\autocite{tokendance}, and KVCOMM~\autocite{kvcomm} share prefix state across agent boundaries to eliminate redundant prefill computation.
At the cluster infrastructure level, Mooncake Store integrates with vLLM to provide a shared, cluster-wide KV cache pool that raises hit rates on agentic workloads from 1.7\% to 92.2\%~\autocite{mooncake_vllm_blog}.
Taking a hardware-centric approach, Beluga~\autocite{beluga} and TraCT~\autocite{tract} explore disaggregated CXL memory pools to enable low-latency KV cache sharing across server nodes over high-speed interconnects.

Yet, as this spectrum of work demonstrates, existing solutions remain fragmented across engine-level heuristics, custom multi-agent runtimes, and specialized KV caching services.
Managing massive, long-lived KV state across thousands of GPUs requires treating non-GPU resident cache as a first-class, managed storage resource rather than a collection of disparate point solutions.
This shift raises a fundamental architectural question: what core capabilities must an inference storage tier provide to reliably and efficiently support fleet-scale agentic workloads?

\subsection{What Inference Wants from Storage}
\label{sec:background_what_storage_wants}

As KV Cache footprints increase, storage becomes an active component of the inference pipeline rather than simply a repository for model checkpoints and training data.
Distributed storage systems are attractive because they provide scalable performance and capacity, transparent data sharing, persistence, and mature enterprise management capabilities.

One of the primary advantages of distributed storage is the ability to scale capacity and performance independently of compute resources.
Software-defined storage deployed on storage-rich servers allows both bandwidth and capacity to grow incrementally, with each additional storage server contributing additional network bandwidth and storage capacity.
Because storage servers are significantly less expensive than GPU servers, expanding storage resources is often substantially more cost-effective than expanding compute infrastructure.
Capacity can also be scaled independently through JBOD or JBOF enclosures, which add drives without requiring additional server nodes.
Distributed file systems can leverage both approaches, allowing operators to optimize either for bandwidth or storage density depending on deployment requirements.

Distributed file systems also provide transparent data sharing through standard file-system interfaces, allowing existing software stacks to access shared data without application modifications.
This capability is particularly valuable for inference workloads, where KV Cache data may be reused across multiple requests and execution engines.
The benefits are especially evident in disaggregated prefill/decode architectures, where prefill and decode workloads execute on separate GPUs or servers.
In these systems, prefill workers generate KV Cache entries for newly appended tokens, while decode workers consume the accumulated KV state.
Shared storage provides a common location through which this state can be exchanged.
In ``DualPath'', \textcite{dualpath} extends this concept further by allowing both prefill and decode workers to load existing KV Cache entries directly from a distributed file system.
Prefill workers compute KV Cache state only for newly added tokens, which are then transferred to decode workers and merged with the KV Cache data already loaded from storage.
A shared KV Cache namespace therefore reduces redundant data movement and avoids maintaining multiple independent copies of the same context across the inference system.

Shared storage also provides persistence and reliability benefits that are difficult to achieve with volatile GPU and DRAM memory alone.
Distributed storage systems commonly support erasure coding, replication, snapshots, and backup capabilities that protect KV Cache data against hardware failures.
Although KV Cache state can always be reconstructed by rerunning the prefill stage, doing so consumes valuable GPU resources that could otherwise be dedicated to serving user requests.
Persistent KV Cache storage enables a system to recover from worker failures without incurring the latency and compute overhead of rebuilding the cache.
This reduces the impact of failures and avoids disruptive cold-start events.

Beyond performance and reliability, enterprise distributed storage systems provide mature operational capabilities for managing data at scale.
Features such as quotas, quality-of-service guarantees, access controls, auditing, and centralized administration allow storage resources to be shared predictably across multiple inference clusters and workloads.
Policy-based tiering further enables operators to balance cost and performance by placing frequently accessed KV Cache data on high-performance storage while migrating colder data to lower-cost capacity tiers.
As KV Cache datasets continue to grow, these management capabilities become increasingly important for maintaining utilization, controlling costs, and preventing storage from becoming a manually managed operational bottleneck.

This paper argues that a distributed storage tier provides a practical solution for managing the storage needs of ever-growing model contexts and caches.
The memory a fleet can offer without such a tier is set by its accelerator count, since DRAM arrives bundled with the nodes that hold the GPUs, while the working set it must retain is set by its session population.
The two scale independently, so a deployment can satisfy its compute demand and still have nowhere to put the state of the sessions that are not currently generating.
How far apart the two fall depends on the model architecture and the workload, which the capacity model quantifies in Section \ref{sec:capacity}; what performance that tier must then deliver is the subject of Section \ref{sec:performance}.

\section{Storage Capacity}
\label{sec:capacity}


In the previous section, we observed that the traditional problems that distributed storage solves at scale map well to the emerging storage problems of agentic workloads.
In this section, we develop an analytical approach based on first principles to quantify the retention requirements of these workloads.
Our goal is to enable inference platform designers to better understand the storage needs of their system apart from compute, and to give guidance for upfront planning.

The key aspect that separates compute from storage demands is understanding that not all agentic sessions are requesting new LLM output tokens at the same time.
These sessions may wait for long running tool calls and human feedback, which extends the usable lifetime of KV Cache context \autocite{tracelab}.
As noted previously, the size and the turn count of these sessions has increased dramatically over chat workloads.
Taken together, this means larger context that must be stored longer.
The gap between active sessions and total sessions is the strongest argument for additional capacity beyond DRAM.

The size of the demand is tempered by efficiency gains in LLM architecture.
Newer models employ cache reduction techniques like grouped query attention (GQA), and multi-head latent attention (MLA) to dramatically reduce the per-token KV Cache size of their attention layers.
Some models even reduce the number of attention layers, relying on hybrid attention mechanisms that replace the majority of attention layers with state space layers whose memory overhead does not scale with prompt length.
Despite model architecture efficiencies, we identify a capacity deficit in a fleet deployment: a fleet sized to hold a workload's active sessions retains only 8--31\% of the context its full session population requires.

\subsection{Terminology and Assumptions}
\label{sec:capacity_terms}


We take a deliberately simplified view of an agentic LLM workflow.
Consider 20,000 sessions, each long-lived enough that we do not expect all of them to be making LLM calls simultaneously, of which 5\% are resident in GPU memory generating tokens at any instant; the context of the remaining sessions has to be held somewhere else.

Assume that each agentic trajectory is currently consuming 120,000 tokens in a particular instance.
For this high level analysis, we define some terminology:
\begin{itemize}
    \item \totalsessions: the total number of sessions that need to generate more tokens before being considered complete.
    For this exercise, we have $total\_sessions = 20,000$.
    \item \residentpct: the fraction of \totalsessions that are actively generating output tokens.
    For this exercise, we have $ resident\_sessions\_percent = 0.05 $, which gives 1,000 resident sessions.
    Counting a session as resident when it has a model request in flight, 5\% sits below the 8.3\% P90 of the Claude Code proxy traces released by SemiAnalysis \autocite{cc_traces_weka}.
    The fraction is set by how much of a session's time is spent outside the GPU: an autonomous trajectory waits only on its own tool calls and runs higher, while one that also waits on human feedback runs lower.
    \item \contextlength: the number of tokens billed to a context at a current time.
    While it is best to assume that the specific context length of a single session sampled at an instant is a random variable with its own distribution, we will assume that the average context length is fixed, such that the context length multiplied by the total number of sessions represents the working set of tokens.
    As stated above, we have $context\_length = 120,000$.
\end{itemize}

Next, we will make some basic assumptions about the compute hardware that is present and the LLM being served:
\begin{itemize}
    \item Each compute node in a cluster has 8 GPUs with 2TiB of DRAM.
    \item Each GPU is similar to an H200 with 140 GiB of HBM.
    \item Not all of either tier is available for session state.
    Only 90\% of a GPU's HBM is usable, or 126.0 GiB of the 140 GiB, since activations, fragmentation, and CUDA graphs occupy the rest.
    Only 80\% of a node's DRAM is available for offload, or 1.6 TiB of the 2 TiB, with the remainder left to the host and the serving stack.
    Both fractions are deliberately generous to the compute platform, since lower figures would leave more of the working set to storage.
    \item KV Cache is stored at fp16, which is the common default and a serving choice independent of weight quantization.
    \item One instance of the model is sharded over some number of GPUs, and both the weights and the attention state of each resident session divide across them.
    We take the division that holds the resident set on the fewest GPUs.
    The weights divide evenly, but how evenly the attention state divides depends on the model's attention design.
    Appendix \ref{appendix:sharding} gives the mechanisms.
    \item We cap how far a model may be divided across nodes, since deeper division serializes execution.
    Latency is not modeled here, but we avoid proposing a layout that would be poor by design.
\end{itemize}

\subsection{Methodology}
The goal of capacity sizing is to first find the compute platform that holds the \emph{resident set}, the 1,000 of 20,000 sessions whose KV Cache is in HBM at a given instant.
We search the ways a model can be divided over GPUs for the division that holds the resident set on the fewest GPUs, then take the minimum number of compute nodes to house them.
The DRAM packaged with those nodes then holds as many sessions as it has room for.
Finally, if that DRAM cannot cover all of \totalsessions, we report the remainder as the capacity \emph{deficit} that a storage tier must hold.
Below, $tp$ is how many GPUs share each layer of the model and $pp$ is how many groups the layers are divided into:

\begin{minted}[linenos, tabsize=2]{text}
# in HBM a rank holds only its own stage's share of the layers, sharded
held(tp, pp):                        # sessions one instance holds in HBM
  room = hbm_per_gpu - weights / (tp * pp)
  kv_shards = 1 if MLA else min(tp, kv_heads)
  worst = max(stage_bytes(stage, kv_shards) for stage in stages(pp))
  return floor(room / worst)

resident_set = resident_sessions_percent * total_sessions

# the layout holding the resident set on the fewest accelerators
tp, pp = argmin(ceil(resident_set / held(tp, pp)) * tp * pp)
         over legal tp, and pp <= 8

instances = ceil(resident_set / held(tp, pp))
nodes     = ceil(instances * tp * pp / gpus_per_node)
dram      = nodes * dram_per_node * dram_util

# below HBM a session is one whole copy: every layer, unsharded
storage_load = (total_sessions - floor(dram / session_bytes)) * session_bytes
\end{minted}

A session does not occupy the same amount of memory in HBM as it does in the tiers below it.
In HBM a rank holds only its own \emph{pipeline stage}, one contiguous group of the model's layers, and only its shard of the cache for those layers.
A session must fit in every stage it flows through, so the largest stage is the one that determines how many sessions an instance holds, and with it how many instances and accelerators the resident set requires.
The tiers below HBM hold the sessions that are not executing, and a session that is not executing is not spread over any ranks, so we charge it one whole copy of its state across all layers.
Only the HBM figure therefore depends on the attention design, through the shard count; Appendix \ref{appendix:sharding} provides further description of this mechanism.

The accelerator count is the only quantity this procedure chooses, and the rest of the sizing follows from it.
The node count follows from the accelerators, and the DRAM follows from the nodes, so the capacity of the second tier arrives as a side effect of a compute decision rather than as a sizing decision of its own.
A larger session population raises the resident set, which raises the accelerator count, which brings proportionally more DRAM with it.

The procedure minimises accelerator count and not latency, which makes the result a capacity floor.
A deployment with time-to-first-token (TTFT) or throughput (i.e. tokens per second) targets may need more accelerators than this, in which case prefill and decode performance sets the GPU count and the DRAM that comes with it.

\subsection{A Worked Example}

To make the procedure concrete we work it through at a reduced scale: Qwen3-32B, a dense 64-layer model
serving 1,000 sessions of 120,000 tokens at 5\% residency.
A session's attention state is organised into eight key-value heads, and we place one instance of the
model on a single node of eight GPUs, so each GPU is given exactly one head.
The state therefore distributes evenly, with no copying and no remainder, and none of the boundary cases
of Appendix \ref{appendix:sharding} arise.
In the notation above this is $tp=8$ with $pp=1$.

The first step is what one session occupies on one GPU.
At fp16 the model holds 256 KiB of cache per token across its 64 layers, or 4 KiB per layer per token,
which over a 120,000 token context is 29.3 GiB for the whole session.
Divided eight ways, one GPU holds 3.66 GiB of that session's cache.

The second step is how many sessions an instance holds, which the leftover HBM determines.
Each GPU offers 126.0 GiB of its 140 GiB once the engine's own allocations are set aside, and the
model's weights divide across the eight GPUs to take 7.6 GiB of that, leaving 118.4 GiB.
The weights are 61.0 GiB, the published checkpoint size for this model's 32.8 billion parameters at bf16.
Dividing that by the 3.66 GiB a session occupies gives 32 sessions per instance.

The third step is the fleet, which follows from the resident set.
Residency of 5\% over 1,000 sessions makes a resident set of 50, and reaching 50 sessions at 32 per
instance requires two instances, so the fleet is 16 GPUs across two nodes.
Those two nodes arrive with 3.2 TiB of usable DRAM, enough for 111 whole sessions at 29.3 GiB each.

The deficit is what remains.
The fleet reaches 111 of the 1,000 sessions in the population, and the state of the other 889 has
nowhere to go without a storage tier, which at 29.3 GiB per session is 25.4 TiB.

\subsection{Results}
\label{sec:results}

We now return to the larger scale analysis posed in Section \ref{sec:capacity_terms} by running the capacity model over three state-of-the-art open-weight models.
All three place among the leading open-weight entries on SWE-bench \autocite{swebench}, so each is a model a platform built today would plausibly serve.
We choose them for the attention architectures they represent, since it is the shape of the cache rather than the size of the model that drives storage demand.
The first model is MiniMax-M2 as the baseline case, served with fp8 weights, which uses grouped-query attention (GQA) in all 62 of its layers.
The next model we report is GLM-5.3, served with bf16 weights.
It uses multi-head latent attention (MLA) to greatly reduce the per-token cache size.
The last model we report is Nemotron-3-Ultra, served with NVFP4 weights.
It lowers its per-token cache dependency by replacing most of its attention layers with Mamba-2 layers, keeping only 12 attention layers against 48 recurrent ones.
All three are mixture-of-experts models, so the weights reported below are the measured checkpoint footprint rather than the parameters any single token activates.
Appendix \ref{appendix:capacity_model} reproduces the model's full output for all three sizings.

MiniMax-M2 uses $tp=8 \times pp=8$ and deploys 4 instances, each holding 259 sessions, requiring 256 GPUs and 32 nodes.
The 20,000 sessions cannot be properly represented on that system: its DRAM covers 51.2 TiB of the 554.3 TiB needed, or about 9\%, and the remaining 503.1 TiB could be easily met by adding external storage to the environment.
Table \ref{tab:storage_leverage} reports the deficit for all three sizings.

GLM-5.3 uses $tp=2 \times pp=8$ and deploys 16 instances, each holding 63 sessions, requiring 256 GPUs and 32 nodes.
One latent per token is shared by all 64 attention heads, so nothing partitions head-wise and every tensor-parallel rank holds a whole copy of the cache, which is why the search keeps $tp$ low and spends its GPUs on pipeline depth instead.
Table \ref{tab:sota} shows that $weights$ and \tokensize move independently, and that it is \tokensize the working set follows: GLM-5.3 has the largest weights of the three, but an 87.75 KiB \tokensize puts its working set at 196.1 TiB.
Its 32 nodes supply the same 51.2 TiB of DRAM, leaving a deficit of 144.9 TiB.

Nemotron uses $tp=2 \times pp=4$ and deploys 3 instances, each holding 387 sessions, requiring 24 GPUs and 3 nodes.
Its hybrid Mamba-2 layers get special handling in the capacity model depending on the checkpointing mechanism.
Mamba-2 layers are recurrent, and keep a constant-size state during generation rather than a cache that grows with sequence length \autocite{trans_are_ssm}.
As a result, if an inference platform wishes to share model caches as is traditional in vLLM's paged attention \autocite{paged_attention}, it needs to checkpoint its Mamba-2 layer states at discrete time intervals \autocite{vllm_hybrid_blog}.

There are three checkpointing regimes.
The first is to checkpoint at the finest granularity the inference platform allows, which we report as a worst case for hybrid model memory usage.
The second thins that set to one state per retention interval, which the engine permits so long as the interval is a multiple of its block size \autocite{vllm_apc_docs}.
The benefit of the finest granularity over a thinned set is questionable, since inference engines can identify the junction points where two sequences diverge and take a checkpoint only where one is useful \autocite{vllm_apc_docs}.
The third keeps a single state per sequence, which assumes no prior state is retained and gives the floor.
This single state regime also represents a pessimistic view of prefix sharing: appending more tokens to a prompt requires only the most recent checkpoint.
Whichever regime a deployment chooses, prior checkpoints never need to be resident in HBM, so their footprint falls entirely on DRAM and storage.
The deficit spans 29.4 TiB at the floor to 133.3 TiB at the finest granularity, and because 24 GPUs bring only 4.8 TiB of DRAM, storage is still needed in every regime.
Note also that the floor is not the per-token figure multiplied out: 12.00 KiB over 120,000 tokens accounts for 26.8 TiB of the 34.2 TiB, and the balance is the recurrent state, which a session holds regardless of how long its context is.
Appendix \ref{appendix:mamba_grid} provides additional details for checkpointing mechanics.

%
%
\begin{table}[H]
\begin{tabular}{|l|l|l|l|l|l|}
\hline
\rowcolor[HTML]{C0C0C0}
Model                & attention & cache layers & weights   & token\_size & working set \\ \hline
MiniMax-M2       & GQA       & 62 of 62     & 447.8 GiB & 248.00 KiB  & 554.3 TiB    \\ \hline
GLM-5.3          & MLA       & 78 of 78     & 703.7 GiB & 87.75 KiB   & 196.1 TiB    \\ \hline
Nemotron-3-Ultra & hybrid    & 12 of 60     & 328.1 GiB & 12.00 KiB   & 34.2 TiB     \\ \hline
\end{tabular}
\caption{Per-session state at a 120,000 token context. \emph{Cache layers} are those whose state grows with context, against the layers that hold state at all; Nemotron's other 48 are recurrent. \emph{Working set} is all 20,000 sessions before any tier holds them, and Nemotron is at its one-state retention floor.}
\label{tab:sota}
\end{table}

\begin{table}[H]
\begin{tabular}{|l|l|l|l|l|l|}
\hline
\rowcolor[HTML]{C0C0C0}
Model and regime          & GPU & inst & sessions/inst & fits w/o storage & storage\_load \\ \hline
MiniMax-M2                        & 256 & 4    & 259           & 2,847 (14\%)      & 503.1 TiB     \\ \hline
GLM-5.3                           & 256 & 16   & 63            & 6,220 (31\%)      & 144.9 TiB     \\ \hline
Nemotron-3-Ultra, dense 8,320 tok & 24  & 3    & 387           & 1,694 (8\%)       & 133.3 TiB     \\ \hline
Nemotron-3-Ultra, 33,280 tok      & 24  & 3    & 387           & 2,698 (13\%)      & 51.7 TiB      \\ \hline
Nemotron-3-Ultra, one state       & 24  & 3    & 387           & 3,803 (19\%)      & 29.4 TiB      \\ \hline
\end{tabular}
\caption{Session population reachable with and without a storage tier, for the three sizings at a 120,000 token context, 20,000 total sessions, and 5\% HBM residency. \emph{Fits w/o storage} is the session count the fleet reaches from HBM and bundled DRAM alone.}
\label{tab:storage_leverage}
\end{table}

\subsection{Discussion}
\label{sec:discussion}

All of the examples shown in Table \ref{tab:storage_leverage} show a dependency on a storage tier beyond DRAM.
The main finding is that more KV efficient models can deploy more instances of their model on the same platform and cover more of their working sets.
This follows from what these architectures set out to do: a design that reduces the HBM a session occupies reduces what the tiers below HBM have to hold as well.
GLM-5.3 and MiniMax-M2 require a large fleet size of 256 GPUs over 32 nodes, but GLM-5.3 deploys 16 instances on that fleet against MiniMax-M2's 4.
Table \ref{tab:sota} shows that despite having more total parameters, GLM-5.3's light per-token footprint allows it to capture a much larger percent of its working set.
This affirms the claim that cache shape is more important than raw model weight load.

Nemotron shows more savings and working set coverage.
Because of its hybrid state layers, its per-token memory usage is much lighter than the other models.
Table \ref{tab:storage_leverage} might look counterintuitive at first because even its one state regime only covers 19\% of its working set compared to GLM-5.3's 31\%.
However, because the model is designed to search for the minimal GPU count that fits the working set, the model only selects 24 GPUs across 3 nodes compared to GLM-5.3's 32 node 256 GPU fleet.
Thus, the available pool of DRAM for Nemotron is only 4.8 TiB as described in Appendix \ref{appendix:nemotron} compared to the 51.2 TiB of DRAM available on the larger platform.
This has two important implications.
The first is that if you were designing a single fleet of 256 GPUs, Nemotron would have its full working set load covered without needing additional storage.
The second is that if you instead did not intend to serve denser models, it would be cost prohibitive to make up the memory deficit by adding 29 extra nodes versus adding a storage tier.

\subsubsection{Marginal benefit}

The deficits above are reported per fleet, which leaves open the question this section set out to answer: what a platform designer should buy to cover them.
We therefore express the result as a marginal benefit, the additional sessions of KV Cache that one more unit of compute or storage can hold.
One MiniMax-M2 session is 28.4 GiB at a 120,000 token context, following from the 248.00 KB per token in Table \ref{tab:sota}, and the two units a designer actually buys are a compute node and an enterprise NVMe drive:

\begin{align*}
    sessions\_per\_node = \frac{2048\ \mathrm{GiB} \cdot 0.8}{28.4\ \mathrm{GiB}} = 57.7 \\
    sessions\_per\_drive = \frac{15\ \mathrm{TiB}}{28.4\ \mathrm{GiB}} = 540.8
\end{align*}
A node contributes 1.6 TiB of usable DRAM and a single 15 TiB drive contributes nine times that capacity, so the drive holds 9.4 times the sessions.
A storage tier therefore covers a workload's retention requirement far more efficiently per unit than compute nodes bought for the DRAM that comes with them, which lets a platform designer size the fleet against compute demand and treat retention as a separate decision.

\subsubsection{Sensitivity to the Residency Fraction}

To show that the need for storage capacity is robust, we provide a short sensitivity study across a range \residentpct values.
The \residentpct value reflects the gap between the portion of the working set that is active versus idle, and the larger that gap, the greater the need for a dedicated storage tier.
Small values represent a larger idle pool whereas larger values represent a more LLM-compute heavy population.

We rerun the previous results from 2-50\%, including the 5\% baseline.
Table \ref{tab:sensitivity} reports the range over \residentpct, and shows the \storageload and accelerator count returned by the capacity model.
A few trivial results follow.
The first is that higher values of \residentpct increase accelerator count because more HBM is needed for proportionally more sessions.
The next is that increased accelerator counts require more compute nodes, which bundle more DRAM with them.
As a result, both the larger pool of available DRAM and the decreasing idle population, the complement of \residentpct, reduce the deficit that storage must cover.

The ability for a model to reduce its dependency on a storage tier is directly correlated to its KV Cache efficiency.
MiniMax-M2 has the highest per-token KV Cache usage, and as a result still requires a storage tier even with $\residentpct = 50\%$
Being more token efficient than MiniMax-M2, GLM reduces its storage dependency faster at $\residentpct = 25\%$.
As per Table \ref{tab:sota}, Nemotron has the smallest per token usage...

\begin{figure}[H]
  \centering
  \includegraphics[width=\linewidth]{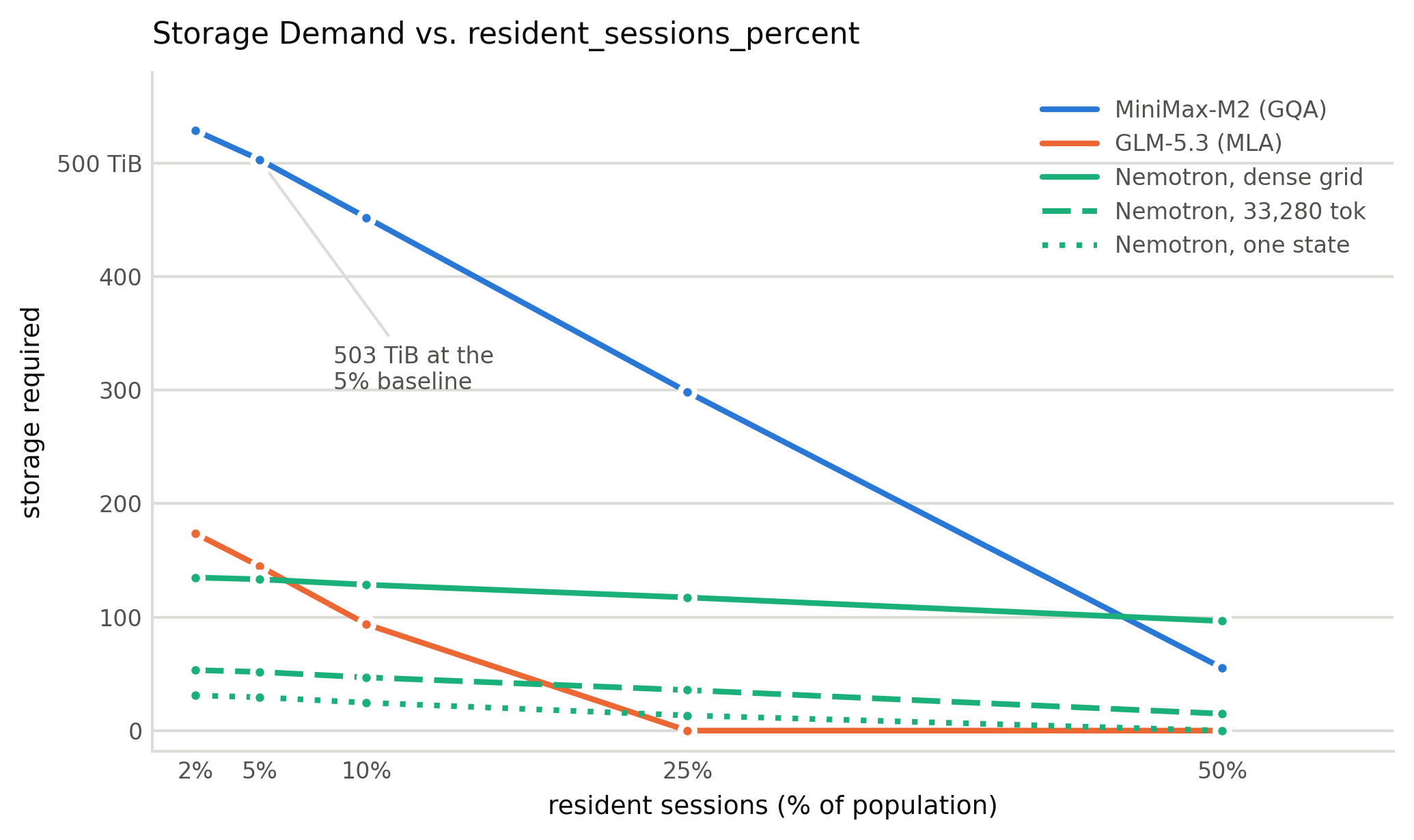}
  \caption{Table \ref{tab:sensitivity} plotted for storage required to meat the capacity deficit.}
  \label{fig:sensitivity}
\end{figure}

Figure \ref{fig:sensitivity} shows the two dense models falling steeply while the Nemotron regimes stay nearly flat.
Raising \residentpct adds resident sessions, each of which needs HBM, and every accelerator that supplies that HBM arrives with a fixed amount of DRAM beside it.
Nemotron fits an order of magnitude more sessions on each accelerator, so the same increase in residency grows its fleet, and therefore its DRAM, by far less.
As stated previously, Nemotron one-state removes it storage dependency once its fleet size reaches 50\% with 208 accelerators, which is similar to the 256 accelerator count that MiniMax and GLM use at the 5\% \residentpct baseline.

Raising \residentpct therefore shrinks the storage requirement without eliminating it: at 25\% residency, already far above what agentic traces exhibit, only GLM-5.3 covers its working set from DRAM alone, while MiniMax-M2 and Nemotron still depend on a storage tier.
The deficit is a property of the workload rather than an artifact of the 5\% baseline, which matters because a real deployment sees a distribution of residency over time rather than a single value.

\begin{table}[H]
\begin{tabular}{|l|r|r|r|r|r|}
\hline
\rowcolor[HTML]{C0C0C0}
Model and regime          & 2\%          & 5\%          & 10\%         & 25\%          & 50\%          \\ \hline
MiniMax-M2                & 528.7 TiB    & 503.1 TiB    & 451.9 TiB    & 298.3 TiB     & 55.1 TiB      \\
\rowcolor[HTML]{EFEFEF}
\quad accelerators        & 128          & 256          & 512          & 1,280         & 2,496         \\ \hline
GLM-5.3                   & 173.7 TiB    & 144.9 TiB    & 93.7 TiB     & ---           & ---           \\
\rowcolor[HTML]{EFEFEF}
\quad accelerators        & 112          & 256          & 512          & 1,280         & 2,544         \\ \hline
Nemotron, dense 8,320 tok & 134.9 TiB    & 133.3 TiB    & 128.5 TiB    & 117.3 TiB     & 96.5 TiB      \\
\rowcolor[HTML]{EFEFEF}
\quad accelerators        & 16           & 24           & 48           & 104           & 208           \\ \hline
Nemotron, 33,280 tok      & 53.3 TiB     & 51.7 TiB     & 46.9 TiB     & 35.7 TiB      & 14.9 TiB      \\
\rowcolor[HTML]{EFEFEF}
\quad accelerators        & 16           & 24           & 48           & 104           & 208           \\ \hline
Nemotron, one state       & 31.0 TiB     & 29.4 TiB     & 24.6 TiB     & 13.4 TiB      & ---           \\
\rowcolor[HTML]{EFEFEF}
\quad accelerators        & 16           & 24           & 48           & 104           & 208           \\ \hline
\end{tabular}
\caption{\storageload as a function of \residentpct, at a 120,000 token context and 20,000 total sessions. Each sizing is re-derived at every residency, so the accelerator count beneath it is the one the layout search picks there. A dash marks a fleet whose bundled DRAM holds the entire working set, leaving no storage requirement. The 5\% column matches Table \ref{tab:storage_leverage}.}
\label{tab:sensitivity}
\end{table}

%
%

%

\subsection{Summary}

Under our model, a fleet sized for this workload reaches only 8\% to 31\% of its session population from HBM and bundled DRAM alone.
Architecture and checkpoint policy move the absolute requirement from 503.1 TiB down to 29.4 TiB across these five sizings, and none of those choices removes the need for a tier beyond DRAM, because the same properties that fit more sessions per GPU also shrink the fleet and the DRAM that came with it.
The capacity requirements for the storage tier also depend on workload properties, where smaller values of \residentpct capture longer lived KV Cache.

It should be stated that the while capacity model proves the necessity of a tier beyond DRAM, it does not prescribe the functions of that tier.
Previously in Section \ref{sec:background_what_storage_wants}, we argued that a distirbuted storage tier solves many of the high-level problems of managming KV Cache state for agentic workloads, including capacity.
However, the 503.1 TiB capacity deficit in Table \ref{tab:storage_leverage} for MiniMaxAI-M2 is a single 15.7 TiB across the fleet of 32 nodes, which can be covered by a single NVMe drive per node.
Capacity alone therefore argues for a tier beyond DRAM rather than for a distributed one.





\section{Performance Requirements}
\label{sec:performance}


Storage performance matters to agentic inference, but only within bounds.
Below some level, retrieving cached state takes longer than recomputing it, and the cache provides no performance benefit.
Above some level, faster storage stops improving session latency, because most of a session's wall-clock time is spent somewhere other than prefill.
As sessions grow longer-lived that upper bound tightens, and the value of a storage tier shifts from how fast it is toward how much it can hold.

Cached state only provides value when it can be retrieved faster than it can be regenerated during prefill, which sets a performance floor for the storage system.
Because prefill is primarily compute-bound, the relevant comparison is between storage throughput and the rate at which a model generates state, so the floor is a property of the model as much as of the tier:
\begin{align}
    T_{retrieve} < T_{recompute} \label{eq:floor}
\end{align}

Equation \ref{eq:floor} is a local view of a single session with uncontested bandwidth to a storage system.
Without additional qualification, a comparison on those terms can show an inflated speedup from storage: a benchmark only doing prefill work with a high match rate does not map to a realistic workload.
Three assumptions separate that figure from a deployable one: (i)
The benchmark gives all of the tier's bandwidth to one reader; (ii) gives all of the accelerator's time to prefill; and (iii) assumes every byte it needs is already cached.
A deployment divides bandwidth across the accelerators it serves, reserves most accelerator time for generating tokens, and finds only some fraction of its context already present.

Each of the three subsections that follow elaborates on one of these assumptions.
Section \ref{sec:session_latency} introduces the fraction $p$ of its time a session spends in prefill, which bounds the speedup that session can see.
Section \ref{sec:fleet_throughput} introduces the hit rate $h$, which limits how much accelerator time a tier saves a fleet.
Section \ref{sec:sizing} divides bandwidth across the $G$ accelerators that share it, and bounds what these fleets require from below and above.

\subsection{Session latency}
\label{sec:session_latency}

There is a performance ceiling, which means an infrastructure designer will begin to see diminishing returns as storage bandwidth increases.
Consider that an agentic computation consists of prefilling a response, generating a response in the decode phase, waiting for tool calls or human responses, and repeating until the session terminates.
We are considering how KV memory performance (storage or otherwise) can impact overall system performance; specifically, we are interested in the speedup of prefill loading over prefill GPU recompute.
Since storage performance only accelerates the prefill phase, and because prefill is only one component of an agentic loop, overall acceleration remains bounded.

A similar boundary analysis is achieved through Amdahl's law (Equation \ref{eq:amdahl}), which predicts the maximum speedup of a parallel process as more processors are added, where:

\begin{itemize}
    \item $S$ is the total speedup relative to a sequential program
    \item $P$ is the proportion of the program that can be parallelized. $(1-P)$ remains the sequential portion.
    \item $N$ is the number of parallel processors. Note that when $N=1$, the denominator collapses to 1, and you get the trivial result of running the entire program sequentially.
\end{itemize}

\begin{align}
    S = \frac{1}{(1-P) + \frac{P}{N}} \label{eq:amdahl}
\end{align}

Equation \ref{eq:new_amdahl} represents Amdahl's law in our context with a few modifications: we replace $P$ with $p$, $N$ with $s$, and $S$ with $S_{overall}$:
\begin{itemize}
    \item Let $S_{overall}$ be the speedup of adding storage bandwidth to an inference system.
    Thus, we are considering the relative speedup of adding storage bandwidth to a system that is otherwise forced to recompute prefill tokens.
    \item Let $s$ = speedup applied to prefill.
    If a GPU produces KV state during prefill at a rate $r$ in bytes per second, which depends on the model, and a storage system provides bandwidth $b$, then $s = \frac{b}{r}$.
    This is analogous to Amdahl's original context, where we can think of additional storage bandwidth as adding more processors, and we can think of the prefill section as the parallelizable part of a program.
    \item Let $p$ be the fraction of total wall-clock time spent in prefill.
    \item Let $T$ = total end-to-end execution time, and $T_p, T_d, T_w$ represent prefill time, decode time, and waiting time for tools and humans respectively:
\end{itemize}

\begin{align}
   T = T_p + T_d + T_w  \label{eq:total_time} \\
   p = \frac{T_p}{T_p + T_d + T_w} \label{eq:p_frac} \\
   S_{overall} = \frac{1}{(1-p) + \frac{p}{s}} \label{eq:new_amdahl} \\
   \lim_{s \to \infty} S_{overall} = \frac{1}{1-p} \label{eq:amdahl_limit}
\end{align}

Equation \ref{eq:amdahl_limit} presents a boundary case for an arbitrarily fast storage system, which shows that the fraction of time spent outside prefill will dominate the execution time.
An important consequence of this model is that if $T_w >> T_p$, the fraction of total time in prefill $p$ trends toward 0, meaning that the relative speedup flattens towards 1.

As the fraction of execution time spent waiting on tools or humans increases, the end-to-end latency benefit of cache retrieval becomes increasingly constrained by Amdahl's Law; the work done by \cite{tracelab} would indeed suggest a stronger emphasis on storage capacity over performance when considering end to end session latency.

\subsection{Fleet throughput}
\label{sec:fleet_throughput}

The bound of the previous section applies to one session, whose wall-clock time is dominated by delays a platform designer does not control.
A platform serves many sessions at once, and the retrieval that barely shortens any one of them still spares the accelerators the work of rebuilding its prefix.
That saving accumulates across every session resuming on the fleet, which is a question of throughput rather than of latency, and it is the one a platform designer can act on.
Reducing prefill remains the objective either way, since the same retrieval that shortens a session also frees the GPU time to admit new sessions or produce additional output tokens, which a platform measures as requests served per second.

A session whose context is retrieved is a session whose prefill is never re-executed.
That prefill would have consumed accelerator time, and the amount is the per-session state divided by the rate an accelerator produces it:
\begin{align}
\text{accelerator time saved per retrieval} = \frac{k}{r} \label{eq:time_returned}
\end{align}
where $k$ is the KV state in bytes that a session holds and $r$ is the rate at which one accelerator produces that state during prefill, as defined above.
In a fleet serving many concurrent sessions, that saved accelerator time is spent on the only other work available.

Let $n$ be the rate at which suspended sessions resume and have their context retrieved.
The rate at which sessions resumed is not the same at which new context is added; a session would have needed its KV state evicted prior to induce a context retrieval.
Scaling Equation \ref{eq:time_returned} by that rate gives the accelerator time saved per second, and the bandwidth required to sustain it is
\begin{align}
\text{accelerator time saved per second} = \frac{n \cdot k}{r} \label{eq:time_rate} \\
b = n \cdot k
\qquad\text{or per accelerator}\qquad
b_g = \frac{n \cdot k}{G} \label{eq:bsizing}
\end{align}
with $G$ the number of accelerators in the fleet.
Equation \ref{eq:time_rate} gives the accelerator time a fleet saves and Equation \ref{eq:bsizing} the bandwidth required to sustain it, both in quantities a deployment can state: how large its sessions are, how often they resume, and how fast its accelerators prefill.

The accelerator time saved on prefill is measured in an increase in requests per second.
A retrieved prefix reaches HBM without the accelerator computing it, which shortens time to first token and lets decode begin sooner, so each request occupies the fleet for less time and the same accelerators admit more of them.
Prefill is compute-intensive and competes with decode for execution opportunities on the same accelerators, and the time no longer spent on redundant prefill is time the scheduler can give to whatever work is pending.
Whether that reduces accelerator count depends on which constraint set that count.
A fleet that bought accelerators to keep up with prefill, rather than to hold its sessions in memory, may need fewer of them once storage serves some of those prefills instead.

Not all prefill can be shifted, since only context already present in the cache can be retrieved.
With $h$ as the fraction of arriving context found in the cache, the accelerator time saved scales to $h \cdot n \cdot k / r$, and the irreducible remainder must still be recomputed.
A deployment with a 50\% hit rate recovers half of what a perfect one would.

Three conditions have to hold for saved accelerator time to increase request throughput.
The retrieval path must be asynchronous, so that transfers proceed on the fabric and copy engines while the accelerators continue to execute for other sequences; a synchronous path spends the accelerator time on waiting instead and saves nothing.
There must be other work resident to fill the saved accelerator time, which holds for continuously batched serving at the session counts the capacity model implies and fails for single-tenant serving.
Lastly, accelerator compute has to be the fleet's bottleneck, since that is the resource storage relieves.

Where the three conditions hold, requests per second on a fixed set of accelerators, measured with the storage tier enabled and disabled, reports the effect directly.
Time to first token on those requests is where the saving originates, and requests per second is where it accumulates.
Nothing in Equations \ref{eq:time_returned} or \ref{eq:bsizing} requires estimating what fraction of accelerator time a workload currently spends on prefill, which would be a far harder quantity to obtain.

\subsection{Sizing a tier against a workload}
\label{sec:sizing}

The bandwidth these fleets require has a floor and an upper bound, and this section places both against the guidance a deployment would otherwise follow.
While more precise data-driven performance analysis is lacking, there still exist historic best-practice recommendations for storage performance sizing.
NVIDIA's reference architecture reports read throughput as an aggregate, 160 GiB/s for a fleet of 1024 GPUs \autocite{ess_reference}.
Dividing those figures gives 160 MiB/s per accelerator, a ratio that holds across every fleet size the architecture reports.
Applying it to the fleets of Table \ref{tab:storage_leverage} requires 40 GiB/s for a 256 GPUs and 3.8 GiB/s for 24 GPUs.
In this section, we claim that guidance is outdated and argue that the demand for KV Cache bandwidth is growing.

A resuming session needs its KV state in HBM, and there are two ways to put it there: the accelerators can recompute the state from the tokens, or a lower tier can transfer the bytes it already holds.
Both fill the same memory with the same bytes, so Equation \ref{eq:floor} is a race between them.
Prefill sets the pace the tier has to beat, at a rate $r$ of bytes of state per second per accelerator, and a retrieval slower than that leaves the session waiting longer than recomputing would have.
We measured $r$ at 2.97 GiB/s on a single H100 running Qwen3-14B, prefilling 500 prompts of 16,000 tokens at a KV footprint of 160 KiB per token, with the accelerator doing nothing else.

That measurement gave the accelerator nothing else to do, so that  2.97 GiB/s measurement is the fastest recompute ever gets and the highest that floor reaches.
A busy fleet runs prefill in whatever time decode leaves it, which slows recompute down, while a retrieval transfers at the same speed either way.
The floor therefore falls as a fleet gets busier, so a rate as low as 160 MiB/s per accelerator beats recomputing only on a fleet that hardly prefills.
That fleet also has little prefill worth saving, so the guidance figure is adequate only where a storage tier has nothing much to offer.

A prefill rate measured on one model and one hardware layout does not transfer to another, which is why a deployment has to take its own measurement.
The quantity $r$ is the state a model emits per unit of prefill computation, and current architectures move it in both directions: mixture-of-experts routing activates a fraction of the weights per token and lowers the computation without changing the state produced, which raises $r$, while MLA and hybrid recurrent layers lower the state itself, which lowers it.
The three sizings differ by more than twenty times on the state they produce per token, which Table \ref{tab:sota} reports as 248.00 KiB for MiniMax-M2 against 12.00 KiB for Nemotron-3-Ultra, so their floors are nowhere near each other.
Measuring $r$ means prefilling a fixed prompt set on the layout the deployment intends to run, then dividing the state produced by the elapsed time and by the accelerators the instance is sharded over.
The result is a per-accelerator rate, and a tier clears the floor when it can sustain that rate to an accelerator for as long as that accelerator has retrievals in flight.

The floor alone does not size a tier, since clearing it establishes only that a retrieval beats recomputing and says nothing about how many retrievals a fleet issues.
The rest of this section bounds the requirement from above, from the rate at which a fleet can take sessions back into HBM.

Equation \ref{eq:bsizing} requires the retrieval rate $n$, which counts only the resumptions that find their state gone from HBM and DRAM.
A session that cycles through a tool call with its state still pinned contributes nothing to it, so $n$ follows from the retention policy as much as from the traffic.
It is bounded, however, by the fleet it resumes into.
A retrieval ends in an HBM slot, and the capacity model gives the number of those slots as \residentpct{} multiplied by \totalsessions{}.
Let $R$ be the number of slots and $d$ be the time a resumed session holds one before the engine reclaims it.
A policy that frees the slot when a turn ends makes $d$ the length of that turn, while one that holds the slot through the following tool call makes it longer, and the residencies in Table \ref{tab:bandwidth} span both choices.

Every retrieval needs a free slot to land in, so retrievals cannot arrive faster than slots are released:
\begin{align}
n \leq \frac{R}{d} \label{eq:nslots}
\end{align}
Substituting Equation \ref{eq:nslots} into Equation \ref{eq:bsizing} gives an upper bound on the bandwidth a deployment requires:
\begin{align}
b \leq \frac{R \cdot k}{d}
\qquad\text{or per accelerator}\qquad
b_g \leq \frac{R \cdot k}{d \cdot G} \label{eq:bbound}
\end{align}
Table \ref{tab:bandwidth} evaluates these over a range of selected residencies.
The bound varies with $1/d$, so a slot held longer needs resupplying less often and the shortest residency is the demanding end of the range.

Of the terms in Equation \ref{eq:bbound}, residency is the one a platform has any control over, allowing the platform to trade storage bandwidth against the HBM a pinned session holds.
The capacity sizing settles $R$ and $G$ before a tier is provisioned, and the model sets how many bytes each token of state takes, though how many of those bytes a retrieval has to read is a matter of what the tiers above storage happened to evict.
Residency, by contrast, comes from a retention policy the operator writes, which decides how long a resumed session keeps its slot once it stops generating and waits on a tool call or a human.
Freeing a slot early costs more than the retrieval that follows, since the returning session also waits behind whatever is queued ahead of it rather than resuming directly \autocite{continuum}.
Pinning avoids both, at the price of HBM another session could have used, and lowers the bandwidth the fleet demands along the way.

\begin{table}[H]
\begin{tabular}{|l|l|l|l|l|l|}
\hline
\rowcolor[HTML]{C0C0C0}
Model & $k$ & GPU & \multicolumn{3}{c|}{\cellcolor[HTML]{C0C0C0}$b$ / $b_g$ (GiB/s) at residency $d$ =} \\ \cline{4-6}
\rowcolor[HTML]{C0C0C0}
 & & & 60 s & 100 s & 300 s \\ \hline
MiniMaxAI/MiniMax-M2 & 28.4 GiB & 256 & 473 / 1.85 & 284 / 1.11 & 95 / 0.37 \\ \hline
zai-org/GLM-5.3 & 10.0 GiB & 256 & 167 / 0.65 & 100 / 0.39 & 33 / 0.13 \\ \hline
NVIDIA-Nemotron-3-Ultra & 1.8 GiB & 24 & 29 / 1.22 & 18 / 0.73 & 6 / 0.24 \\ \hline
\end{tabular}
\caption{Equation \ref{eq:bbound} evaluated at a 120,000 token context and the layouts of Table \ref{tab:storage_leverage}, with $R = 1{,}000$ resident slots. Each cell gives the aggregate bound $b$ and the per-accelerator bound $b_g$. $d$ is the interval a retention policy holds a slot, which the shortest residency here takes as a turn alone and the longest as a turn and the tool call after it. $k$ is the state one retrieval reads, and Nemotron appears once, since a hit resumes from a single recurrent checkpoint under any retention regime.}
\label{tab:bandwidth}
\end{table}

The spread across the three sizings follows the per-token footprints above, so the architectures that hold more sessions per accelerator in the capacity model also resume more of them per unit of bandwidth here.

A retrieval that clears the floor saves the accelerator time its prefill would have taken, which is what Section \ref{sec:fleet_throughput} sets out to recover, and a retrieval below the floor saves none of it.
The upper bound of 0.65 to 1.85 GiB/s per accelerator is the separate question of how much a fleet could draw on a sustained basis before free slots rather than bandwidth hold it back.
Guidance of 160 MiB/s per accelerator sits below 0.65 GiB/s by a factor of four, which is the one conclusion here that does not depend on a deployment's own numbers.
That figure was derived before agentic workloads emerged, for a tier serving inference, fine-tuning, and training alike, and neither assumption holds for a fleet resuming sessions from storage.

Both tables above take $k$ from a full miss at a 120,000 token context, while a resumption that finds part of its prefix still cached fetches only the remainder, so $k$ is a distribution set by eviction behavior rather than a property of the model.  Instrumenting the eviction path of the last memory tier a deployment already has would measure it: recording a prefix hash, a byte count, and a timestamp on eviction, then matching resumptions against those records, counts the misses that would have been hits and reports the byte counts they would have fetched.  Such an instrument runs on a fleet with no storage tier at all, which is the fleet whose sizing is in question.
\subsection{Summary}

Performance for storage should meet-or-beat GPU prefill for fetching cached state to be effective.
Averaged over a whole session, latency improvement is bottlenecked by tool calls and human latency, so it is possible to oversize bandwidth and receive no additional latency benefit.
The delay a user actually notices, however, is the one after they reply, and a session resuming from storage starts generating without rebuilding its history first.
The direct benefit of storage bandwidth most cleanly translates to a reduction of TTFT on the percentage of prefills that are cacheable.
As sessions spend more of their lives waiting, that ceiling tightens further, at which point capacity may become more important than raw speed.

Performance recommendations for a storage tier have many dependencies.
Storage must match prefill performance for how often prefill occurs, the fraction of prefill that is cacheable, and the retrieval rate of KV Cache that is fetched from storage to HBM, the latter of which depends on the DRAM miss rate.
To make matters more complicated, model architecture also affects storage bandwidth requirements: more compute efficient models produce tokens faster which raises bandwidth to match, and more efficient KV Cache representations lower the bytes fetched per token which lowers it.

We suggest that previous AI-platform recommendations undershoot bandwidth requirements for a storage tier, and recommend that platform designers take measurements per their model and workload properties.
The simplest recommendation is to instrument the cache tiers above storage to determine the volume of data being redundantly prefilled that could have been cached, size a storage tier's performance against that volume, and verify the result as a TTFT improvement.


\section{Limitations and Future Work}


While the capacity sizing model we present is storage oriented, it is not a complete picture for deployment sizing.
A more complete model would need to model performance, where a KV capacity model only captures one particular floor:
\begin{align}
    gpus\_needed = max(N_{KV}, N_{prefill\_flops}, N_{decode\_bw})
\end{align}
Each term is the accelerator count that one constraint alone would demand: $N_{KV}$ to hold the resident state, which is what we compute, $N_{prefill\_flops}$ to meet the prefill rate the workload arrives at, and $N_{decode\_bw}$ to sustain decode against memory bandwidth.

The term $resident\_sessions\_percent = 0.05$ was selected from a single public trace, and the value of 120,000 tokens per session
was chosen as a constant.
The capacity model should be re-evaluated over a distribution drawn from additional data sources, or verified using discrete-event simulation.
Additionally, every quantity here is steady state average, and discrete-event simulation could provide additional insight and tail behaviors for key metrics like TTFT.

The hit rate $h$ is likely a function of cache size and speed: a tier too small evicts data that would have been reused, and a tier too slow has retrievals aborted to preserve service level objectives and counted as misses.
The workload sets what is available to hit, but the tier sets how much of it is there when a session asks, so $h$ cannot be settled before the tier exists and has to be measured once it is running.
The session residency $d$ is likewise selected rather than measured, and since the bandwidth bound is linear in $1/d$, that choice sets the bandwidth figures we report.

Neither model settles what kind of tier a deployment should build, since capacity and bandwidth alone argue for a tier beyond DRAM rather than for a distributed one.
Further work should focus on the properties that set distributed storage apart, such as cache sharing, robustness, and scheduling flexibility.

\section{Conclusion}

Agentic workloads are changing the relationship between compute and memory in AI infrastructure.
Because only a fraction of sessions actively generate tokens at any point in time, the total state associated with a workload can substantially exceed the amount of state resident in GPU memory. Under these conditions, scaling memory solely through additional GPU servers becomes increasingly inefficient.

Our simplified capacity analysis shows that storage tier provides an independent and far more granular mechanism for scaling model state.
While the precise storage requirements of a deployment depend on workload characteristics, the analysis suggests that storage capacity can grow much more efficiently than GPU-attached memory when resident compute demand remains low relative to total session state.

We further show that storage requirements are bounded by both a performance floor and an Amdahl-limited performance ceiling.
As agentic workflows become longer-lived and spend more time waiting on tools and human responses, the end-to-end latency a session sees improves less, while the accelerator time saved by not recomputing a prefix accumulates across every session the fleet resumes.

Neither analysis argues for a distributed tier on its own, since a drive per node would cover the capacity these sizings require.
What a shared tier adds are the properties of Section \ref{sec:background_what_storage_wants}: state that any engine can reach, capacity and bandwidth that scale without purchasing accelerators, durability across worker failure, and the quotas, quality of service, and policy-based tiering that let one tier serve many inference clusters.
The sizing models say how large that tier has to be, and those properties are the reason to build it as shared infrastructure.

Consequently, distributed storage should not be viewed merely as a cache tier for inference systems.
For agentic workloads, it becomes a first-class resource for scaling session state without expanding the accelerator fleet to hold it, and for spending the prefill compute a fleet already has on new work rather than on rebuilding context it discarded.

\clearpage
\printbibliography

@techreport{ess_reference,
  author      = {IBM},
  
  title       = {IBM Storage Scale and IBM Storage
Scale System 6000 for NVIDIA
Enterprise Partners},
  institution = {International Business Machines (IBM)},
  year        = {2025},
  type        = {Reference Architecture},
  url         = {https://www.ibm.com/products/storage-scale/nvidia}
}

@misc{tracelab,
      title={TraceLab: Characterizing Coding Agent Workloads for LLM Serving}, 
      author={Kan Zhu and Mathew Jacob and Chenxi Ma and Yi Pan and Stephanie Wang and Arvind Krishnamurthy and Baris Kasikci},
      year={2026},
      eprint={2606.30560},
      archivePrefix={arXiv},
      primaryClass={cs.LG},
      url={https://arxiv.org/abs/2606.30560}, 
}

@misc{vllm_offload_blog,
  author       = {Or Ozeri and Danny Harnik and Ronen Schaffer and Itay Etelis and Varun Sundar Rabindranath},
  title        = {Tiered KV Cache Offloading in vLLM},
  howpublished = {vLLM},
  year         = {2026},
  url          = {https://vllm.ai/blog/2026-09-10-tiered-kv-offloading},
  note         = {Accessed: Sept 11, 2026}
}

@misc{marconi,
      title={Marconi: Prefix Caching for the Era of Hybrid LLMs}, 
      author={Rui Pan and Zhuang Wang and Zhen Jia and Can Karakus and Luca Zancato and Tri Dao and Yida Wang and Ravi Netravali},
      year={2025},
      eprint={2411.19379},
      archivePrefix={arXiv},
      primaryClass={cs.DC},
      url={https://arxiv.org/abs/2411.19379}, 
}

@misc{trans_are_ssm,
      title={Transformers are SSMs: Generalized Models and Efficient Algorithms Through Structured State Space Duality}, 
      author={Tri Dao and Albert Gu},
      year={2024},
      eprint={2405.21060},
      archivePrefix={arXiv},
      primaryClass={cs.LG},
      url={https://arxiv.org/abs/2405.21060}, 
}

@misc{DSA,
      title={DeepSeek-V3.2: Pushing the Frontier of Open Large Language Models}, 
      author={DeepSeek-AI and Aixin Liu and Aoxue Mei and Bangcai Lin and Bing Xue and Bingxuan Wang and Bingzheng Xu and Bochao Wu and Bowei Zhang and Chaofan Lin and Chen Dong and Chengda Lu and Chenggang Zhao and Chengqi Deng and Chenhao Xu and Chong Ruan and Damai Dai and Daya Guo and Dejian Yang and Deli Chen and Erhang Li and Fangqi Zhou and Fangyun Lin and Fucong Dai and Guangbo Hao and Guanting Chen and Guowei Li and H. Zhang and Hanwei Xu and Hao Li and Haofen Liang and Haoran Wei and Haowei Zhang and Haowen Luo and Haozhe Ji and Honghui Ding and Hongxuan Tang and Huanqi Cao and Huazuo Gao and Hui Qu and Hui Zeng and Jialiang Huang and Jiashi Li and Jiaxin Xu and Jiewen Hu and Jingchang Chen and Jingting Xiang and Jingyang Yuan and Jingyuan Cheng and Jinhua Zhu and Jun Ran and Junguang Jiang and Junjie Qiu and Junlong Li and Junxiao Song and Kai Dong and Kaige Gao and Kang Guan and Kexin Huang and Kexing Zhou and Kezhao Huang and Kuai Yu and Lean Wang and Lecong Zhang and Lei Wang and Liang Zhao and Liangsheng Yin and Lihua Guo and Lingxiao Luo and Linwang Ma and Litong Wang and Liyue Zhang and M. S. Di and M. Y Xu and Mingchuan Zhang and Minghua Zhang and Minghui Tang and Mingxu Zhou and Panpan Huang and Peixin Cong and Peiyi Wang and Qiancheng Wang and Qihao Zhu and Qingyang Li and Qinyu Chen and Qiushi Du and Ruiling Xu and Ruiqi Ge and Ruisong Zhang and Ruizhe Pan and Runji Wang and Runqiu Yin and Runxin Xu and Ruomeng Shen and Ruoyu Zhang and S. H. Liu and Shanghao Lu and Shangyan Zhou and Shanhuang Chen and Shaofei Cai and Shaoyuan Chen and Shengding Hu and Shengyu Liu and Shiqiang Hu and Shirong Ma and Shiyu Wang and Shuiping Yu and Shunfeng Zhou and Shuting Pan and Songyang Zhou and Tao Ni and Tao Yun and Tian Pei and Tian Ye and Tianyuan Yue and Wangding Zeng and Wen Liu and Wenfeng Liang and Wenjie Pang and Wenjing Luo and Wenjun Gao and Wentao Zhang and Xi Gao and Xiangwen Wang and Xiao Bi and Xiaodong Liu and Xiaohan Wang and Xiaokang Chen and Xiaokang Zhang and Xiaotao Nie and Xin Cheng and Xin Liu and Xin Xie and Xingchao Liu and Xingkai Yu and Xingyou Li and Xinyu Yang and Xinyuan Li and Xu Chen and Xuecheng Su and Xuehai Pan and Xuheng Lin and Xuwei Fu and Y. Q. Wang and Yang Zhang and Yanhong Xu and Yanru Ma and Yao Li and Yao Li and Yao Zhao and Yaofeng Sun and Yaohui Wang and Yi Qian and Yi Yu and Yichao Zhang and Yifan Ding and Yifan Shi and Yiliang Xiong and Ying He and Ying Zhou and Yinmin Zhong and Yishi Piao and Yisong Wang and Yixiao Chen and Yixuan Tan and Yixuan Wei and Yiyang Ma and Yiyuan Liu and Yonglun Yang and Yongqiang Guo and Yongtong Wu and Yu Wu and Yuan Cheng and Yuan Ou and Yuanfan Xu and Yuduan Wang and Yue Gong and Yuhan Wu and Yuheng Zou and Yukun Li and Yunfan Xiong and Yuxiang Luo and Yuxiang You and Yuxuan Liu and Yuyang Zhou and Z. F. Wu and Z. Z. Ren and Zehua Zhao and Zehui Ren and Zhangli Sha and Zhe Fu and Zhean Xu and Zhenda Xie and Zhengyan Zhang and Zhewen Hao and Zhibin Gou and Zhicheng Ma and Zhigang Yan and Zhihong Shao and Zhixian Huang and Zhiyu Wu and Zhuoshu Li and Zhuping Zhang and Zian Xu and Zihao Wang and Zihui Gu and Zijia Zhu and Zilin Li and Zipeng Zhang and Ziwei Xie and Ziyi Gao and Zizheng Pan and Zongqing Yao and Bei Feng and Hui Li and J. L. Cai and Jiaqi Ni and Lei Xu and Meng Li and Ning Tian and R. J. Chen and R. L. Jin and S. S. Li and Shuang Zhou and Tianyu Sun and X. Q. Li and Xiangyue Jin and Xiaojin Shen and Xiaosha Chen and Xinnan Song and Xinyi Zhou and Y. X. Zhu and Yanping Huang and Yaohui Li and Yi Zheng and Yuchen Zhu and Yunxian Ma and Zhen Huang and Zhipeng Xu and Zhongyu Zhang and Dongjie Ji and Jian Liang and Jianzhong Guo and Jin Chen and Leyi Xia and Miaojun Wang and Mingming Li and Peng Zhang and Ruyi Chen and Shangmian Sun and Shaoqing Wu and Shengfeng Ye and T. Wang and W. L. Xiao and Wei An and Xianzu Wang and Xiaowen Sun and Xiaoxiang Wang and Ying Tang and Yukun Zha and Zekai Zhang and Zhe Ju and Zhen Zhang and Zihua Qu}, year={2025}, eprint={2512.02556}, archivePrefix={arXiv},
      year={2025},
      eprint={2512.02556},
      archivePrefix={arXiv},
      primaryClass={cs.CL},
      url={https://arxiv.org/abs/2512.02556},
}

@misc{vllm_apc_docs,
  author       = {{vLLM Project}},
  title        = {Automatic Prefix Caching},
  howpublished = {vLLM documentation},
  year         = {2026},
  url          = {https://docs.vllm.ai/en/latest/features/automatic_prefix_caching/},
  note         = {Accessed: Oct 14, 2026}
}

@misc{vllm_hybrid_blog,
  author       = {{vLLM Team at IBM}},
  title        = {Hybrid Models as First-Class Citizens in vLLM},
  howpublished = {PyTorch Blog},
  year         = {2025},
  month        = nov,
  url          = {https://pytorch.org/blog/hybrid-models-as-first-class-citizens-in-vllm/},
  note         = {Accessed: Oct 19, 2026}
}

@inproceedings{paged_attention,
  title={Efficient Memory Management for Large Language Model Serving with {PagedAttention}},
  author={Woosuk Kwon and Zhuohan Li and Siyuan Zhuang and Ying Sheng and Lianmin Zheng and Cody Hao Yu and Joseph E. Gonzalez and Hao Zhang and Ion Stoica},
  booktitle={Proceedings of the 29th Symposium on Operating Systems Principles (SOSP '23)},
  year={2023},
  address={Koblenz, Germany},
  publisher={ACM},
  pages={611--626},
  doi={10.1145/3600006.3613165},
  eprint={2309.06180},
  archivePrefix={arXiv},
  primaryClass={cs.LG},
  url={https://arxiv.org/abs/2309.06180}
}

@inproceedings{sglang,
  title={{SGLang}: Efficient Execution of Structured Language Model Programs},
  author={Lianmin Zheng and Liangsheng Yin and Zhiqiang Xie and Chuyue Sun and Jeff Huang and Cody Hao Yu and Shiyi Cao and Christos Kozyrakis and Ion Stoica and Joseph E. Gonzalez and Clark Barrett and Ying Sheng},
  booktitle={Advances in Neural Information Processing Systems 37 (NeurIPS 2024)},
  year={2024},
  publisher={Curran Associates, Inc.},
  pages={62557--62583},
  doi={10.52202/079017-2000},
  eprint={2312.07104},
  archivePrefix={arXiv},
  primaryClass={cs.AI},
  url={https://arxiv.org/abs/2312.07104}
}

@inproceedings{orca_serving,
  title={Orca: A Distributed Serving System for {Transformer-Based} Generative Models},
  author={Gyeong-In Yu and Joo Seong Jeong and Geon-Woo Kim and Soojeong Kim and Byung-Gon Chun},
  booktitle={16th USENIX Symposium on Operating Systems Design and Implementation (OSDI 22)},
  year={2022},
  address={Carlsbad, CA},
  publisher={USENIX Association},
  pages={521--538},
  isbn={978-1-939133-28-1},
  url={https://www.usenix.org/conference/osdi22/presentation/yu}
}

@inproceedings{swebench,
  title={{SWE}-bench: Can Language Models Resolve Real-World {GitHub} Issues?},
  author={Carlos E. Jimenez and John Yang and Alexander Wettig and Shunyu Yao and Kexin Pei and Ofir Press and Karthik Narasimhan},
  booktitle={The Twelfth International Conference on Learning Representations (ICLR)},
  year={2024},
  eprint={2310.06770},
  archivePrefix={arXiv},
  primaryClass={cs.CL},
  url={https://openreview.net/forum?id=VTF8yNQM66}
}

@inproceedings{splitwise,
  title={Splitwise: Efficient Generative {LLM} Inference Using Phase Splitting},
  author={Pratyush Patel and Esha Choukse and Chaojie Zhang and Aashaka Shah and {\'I}{\~n}igo Goiri and Saeed Maleki and Ricardo Bianchini},
  booktitle={2024 ACM/IEEE 51st Annual International Symposium on Computer Architecture (ISCA)},
  year={2024},
  pages={118--132},
  doi={10.1109/ISCA59077.2024.00019},
  eprint={2311.18677},
  archivePrefix={arXiv},
  primaryClass={cs.AR},
  url={https://arxiv.org/abs/2311.18677}
}

@inproceedings{burstgpt,
  title={{BurstGPT}: A Real-World Workload Dataset to Optimize {LLM} Serving Systems},
  author={Yuxin Wang and Yuhan Chen and Zeyu Li and Xueze Kang and Yuchu Fang and Yeju Zhou and Yang Zheng and Zhenheng Tang and Xin He and Rui Guo and Xin Wang and Qiang Wang and Amelie Chi Zhou and Xiaowen Chu},
  booktitle={Proceedings of the 31st ACM SIGKDD Conference on Knowledge Discovery and Data Mining V.2 (KDD '25)},
  year={2025},
  address={Toronto, ON, Canada},
  publisher={ACM},
  doi={10.1145/3711896.3737413},
  eprint={2401.17644},
  archivePrefix={arXiv},
  primaryClass={cs.DC},
  url={https://arxiv.org/abs/2401.17644}
}

@inproceedings{kvcache_wild,
  title={{KVCache} Cache in the Wild: Characterizing and Optimizing {KVCache} Cache at a Large Cloud Provider},
  author={Jiahao Wang and Jinbo Han and Xingda Wei and Sijie Shen and Dingyan Zhang and Chenguang Fang and Rong Chen and Wenyuan Yu and Haibo Chen},
  booktitle={2025 USENIX Annual Technical Conference (USENIX ATC 25)},
  year={2025},
  address={Boston, MA},
  publisher={USENIX Association},
  pages={465--482},
  isbn={978-1-939133-48-9},
  eprint={2506.02634},
  archivePrefix={arXiv},
  primaryClass={cs.DC},
  url={https://www.usenix.org/conference/atc25/presentation/wang-jiahao}
}

@misc{lmcache,
  author={Yuhan Liu and Yihua Cheng and Jiayi Yao and Yuwei An and Xiaokun Chen and Shaoting Feng and Yuyang Huang and Samuel Shen and Rui Zhang and Kuntai Du and Junchen Jiang},
  title={{LMCache}: An Efficient {KV} Cache Layer for Enterprise-Scale {LLM} Inference},
  year={2025},
  eprint={2510.09665},
  archivePrefix={arXiv},
  primaryClass={cs.LG},
  url={https://arxiv.org/abs/2510.09665}
}

@misc{continuum,
  author={Hanchen Li and Runyuan He and Qiuyang Mang and Qizheng Zhang and Huanzhi Mao and Xiaokun Chen and Hangrui Zhou and Huanchen Zhang and Alvin Cheung and Joseph Gonzalez and Ion Stoica},
  title={Continuum: Efficient and Robust Multi-Turn {LLM} Agent Scheduling with {KV} Cache Time-to-Live},
  year={2025},
  eprint={2511.02230},
  archivePrefix={arXiv},
  primaryClass={cs.OS},
  url={https://arxiv.org/abs/2511.02230}
}

@misc{mori,
  author={Tian Xia and Hanchen Li and Zhifei Li and Xiaokun Chen and Hao Kang and Yifan Qiao and Yi Xu and Ion Stoica},
  title={Idleness is Relative: Exploiting Tool-Call Idle Windows for Offloading in Agentic Systems with {MORI}},
  year={2026},
  eprint={2606.00866},
  archivePrefix={arXiv},
  primaryClass={cs.OS},
  url={https://arxiv.org/abs/2606.00866}
}

@inproceedings{dualpath,
  author={Yongtong Wu and Shaoyuan Chen and Rilin Huang and Yixuan Tan and Yinmin Zhong and Mingxing Zhang and Xin Jin and Panpan Huang},
  title={{DualPath}: Accelerating Agentic {LLM} Inference by Harvesting Disaggregated {KV}-Cache Storage {I/O}},
  booktitle={Proceedings of the ACM SIGCOMM 2026 Conference},
  pages={16--29},
  year={2026},
  publisher={ACM},
  doi={10.1145/3789240.3829159},
  note={arXiv:2602.21548}
}

@online{mooncake_vllm_blog,
  author={Yifan Qiao and Trong Dao Le and Ao Shen and Zhewen Li and Bowen Wang},
  title={Serving Agentic Workloads at Scale with {vLLM} x {Mooncake}},
  organization={vLLM Blog},
  date={2026-05-06},
  url={https://vllm.ai/blog/2026-05-06-mooncake-store}
}

@online{nvidia_dynamo,
  author={Ekin Karabulut, Oz Bar-Shalom, Julie Adrounie and Anish Maddipoti},
  title={Smart Multi-Node Scheduling for Fast and Efficient LLM Inference with NVIDIA Run:ai and NVIDIA Dynamo},
  organization={NVIDIA},
  date={2025-09-29},
  url={https://developer.nvidia.com/blog/smart-multi-node-scheduling-for-fast-and-efficient-llm-inference-with-nvidia-runai-and-nvidia-dynamo/}
}

@article{beluga,
  author={Xinjun Yang and Qingda Hu and Junru Li and Feifei Li and Yicong Zhu and Yuqi Zhou and Qiuru Lin and Jian Dai and Yang Kong and Jiayu Zhang and Guoqiang Xu and Qiang Liu},
  title={Beluga: A {CXL}-Based Memory Architecture for Scalable and Efficient {LLM} {KVCache} Management},
  journal={Proceedings of the ACM on Management of Data},
  volume={4},
  number={1},
  pages={1--29},
  year={2026},
  doi={10.1145/3786627},
  note={SIGMOD 2026}
}

@misc{tract,
  author={Dongha Yoon and Younghoon Min and Hoshik Kim and Sam H. Noh and Jongryool Kim},
  title={{TraCT}: Disaggregated {LLM} Serving with {CXL} Shared Memory {KV} Cache at Rack-Scale},
  year={2025},
  eprint={2512.18194},
  archivePrefix={arXiv},
  primaryClass={cs.DC},
  url={https://arxiv.org/abs/2512.18194}
}

@inproceedings{kvflow,
  author={Zaifeng Pan and Ajjkumar Dahyalal Patel and Yipeng Shen and Zhengding Hu and Yue Guan and Wan-Lu Li and Lianhui Qin and Yida Wang and Yufei Ding},
  title={{KVFlow}: Efficient Prefix Caching for Accelerating {LLM}-Based Multi-Agent Workflows},
  booktitle={Advances in Neural Information Processing Systems 38 (NeurIPS 2025)},
  pages={139912--139931},
  year={2025},
  doi={10.52202/085713-4208},
  url={https://arxiv.org/abs/2507.07400}
}

@misc{tokendance,
  author={Zhuohang Bian and Feiyang Wu and Chengrui Zhang and Hangcheng Dong and Yun Liang and Youwei Zhuo},
  title={{TokenDance}: Scaling Multi-Agent {LLM} Serving via Collective {KV} Cache Sharing},
  year={2026},
  eprint={2604.03143},
  archivePrefix={arXiv},
  primaryClass={cs.DC},
  url={https://arxiv.org/abs/2604.03143}
}

@inproceedings{kvcomm,
  author={Hancheng Ye and Zhengqi Gao and Mingyuan Ma and Qinsi Wang and Yuzhe Fu and Ming-Yu Chung and Yueqian Lin and Zhijian Liu and Jianyi Zhang and Danyang Zhuo and Yiran Chen},
  title={{KVCOMM}: Online Cross-context {KV}-cache Communication for Efficient {LLM}-based Multi-agent Systems},
  booktitle={Advances in Neural Information Processing Systems 38 (NeurIPS 2025)},
  pages={20359--20405},
  year={2025},
  doi={10.52202/085713-0605},
  url={https://arxiv.org/abs/2510.12872}
}

@misc{cc_traces_weka,
  author={{SemiAnalysis}},
  title={{cc-traces-weka}: {WekaTrace} corpus derived from {Claude Code} proxy traces},
  year={2026},
  howpublished={Hugging Face dataset},
  note={183 sessions, 44,990 model requests},
  url={https://huggingface.co/datasets/semianalysisai/cc-traces-weka-061326}
}

@misc{moe_sparsely_gated,
  author={Noam Shazeer and Azalia Mirhoseini and Krzysztof Maziarz and Andy Davis and Quoc Le and Geoffrey Hinton and Jeff Dean},
  title={Outrageously Large Neural Networks: The Sparsely-Gated Mixture-of-Experts Layer},
  year={2017},
  eprint={1701.06538},
  archivePrefix={arXiv},
  primaryClass={cs.LG},
  doi={10.48550/arXiv.1701.06538},
  url={https://arxiv.org/abs/1701.06538}
}

@article{switch_transformer,
  author={William Fedus and Barret Zoph and Noam Shazeer},
  title={{Switch Transformers}: Scaling to Trillion Parameter Models with Simple and Efficient Sparsity},
  journal={Journal of Machine Learning Research},
  year={2022},
  volume={23},
  number={120},
  pages={1--39},
  eprint={2101.03961},
  archivePrefix={arXiv},
  primaryClass={cs.LG},
  url={https://arxiv.org/abs/2101.03961}
}
\clearpage

\begin{appendices}

\section{Sharding an Instance Across GPUs}
\label{appendix:sharding}

The capacity model divides one instance of a model over its GPUs by two mechanisms, and they do not
behave the same way for the KV Cache. The memory load to be divided across the fleet is
$resident\_sessions\_percent \cdot total\_sessions \cdot context\_length$ in addition to the model
weights.

\emph{Tensor parallelism} splits individual layers across ranks, so every rank participates in every
layer and an all-reduce follows each one. The latency of those all-reduces is low enough to be practical
only over an intra-node interconnect such as NVLink, so tensor parallelism divides a model within a node
and the model caps its degree at the GPUs a node holds.
It splits the KV Cache by attention head, which means it stops dividing once each rank holds a single
KV head: past that point raising the degree replicates the cache rather than sharding it.
Multi-head latent attention (MLA) does not split under tensor parallelism at all.
It compresses the keys and values of a token into one latent vector that every attention head reads, and a vector shared by all heads cannot be
partitioned by head, so each rank holds a whole copy of the cache however high the degree is raised.

\emph{Pipeline parallelism} instead assigns each rank a contiguous group of layers, a
\emph{pipeline stage}, and stages them sequentially. It therefore never replicates the cache: a rank
holds state only for its own layers.
What limits it is an uneven split, since a session must fit every stage it flows through and the largest stage determines how many sessions an instance holds.
Deep pipelines also serialize execution, and since latency is outside the scope of this model, we cap pipeline depth at eight stages.

These two mechanisms are enough to capture the effect we are after, which is how an attention design
changes the memory a session occupies once a model is spread over accelerators.
Tensor parallelism exposes the replication that grouped-query and latent attention incur differently, and pipeline parallelism exposes the uneven layer split that hybrid models produce.
Production engines have further mechanisms we do not model, the most consequential being data-parallel attention, as used by GLM and DeepSeek.
It replicates the attention computation across ranks but gives each rank its own sequences, so a latent cache is divided by sequence instead of copied onto every rank.

\section{Capacity Model Calculations}
\label{appendix:capacity_model}

This appendix holds the raw output of the capacity model for the three configurations discussed under
Key Storage Properties, reproduced verbatim so the arithmetic behind the summary tables can be
checked.

The model uses a best fit approach by figuring out the memory load for a \residentpct of 5\% out of 20,000 \totalsessions.

\subsection{MiniMax-M2}

\begin{minted}{text}
==============================================================
 MiniMaxAI/MiniMax-M2  @ 120,000 tok  |  KV fp16  |  GQA
==============================================================

PER-SESSION KV
      248.00 KiB/token  x 120,000 tokens  =  28.4 GiB

MODEL  (one instance = one model, sharded over tp x pp GPUs)
  tp=8 x pp=8 (auto: fewest GPUs for 1,000 resident, pp<=8)
  NB  pp=8 splits 62 layers; attention layers per stage: 8,8,8,8,8,8,7,7
      a session must fit every stage, so the largest one (469 MiB) caps the instance
  hbm/gpu   = 140 GiB x 0.90 = 126.0 GiB  (64 GPU = 7.9 TiB/inst)
  per rank  = that - 7.0 GiB weights (447.8 GiB / 64) = 119.0 GiB free
  resident  = 119.0 GiB / 469 MiB largest stage = 259/instance (4.05/GPU)
  instances = ceil(1,000 resident / 259) = 4  ->  256 GPU, 32 nodes
  dram      = nodes x 2048 GiB x 0.80

LOAD
  total       20,000 sessions    554.3 TiB   2.40 B tok
  resident     1,000 sessions     27.7 TiB   120.0 M tok   (5.0%)

TIERS
  tier        sessions    capacity   note
  --------- ---------- -----------   ------------------------
  HBM            1,000    29.8 TiB   4 inst x 64 GPU (tp8 x pp8) = 256 GPU
  DRAM           1,847    51.2 TiB   packaged with 32 nodes

RESULT
  256 GPU (32 nodes x 8) to hold 1,000 sessions' KV resident in HBM
  fleet DRAM holds 1,847 of 20,000 sessions (9%)
  storage needed for the other 18,153: 503.1 TiB

\end{minted}

\subsection{GLM-5.3}

\begin{minted}{text}
==============================================================
 zai-org/GLM-5.3  @ 120,000 tok  |  KV bf16  |  MLA
==============================================================

PER-SESSION KV
       87.75 KiB/token  x 120,000 tokens  =  10.0 GiB

MODEL  (one instance = one model, sharded over tp x pp GPUs)
  tp=2 x pp=8 (auto: fewest GPUs for 1,000 resident, pp<=8)
  NB  MLA: one latent per token shared by all 64 heads, so nothing
      head-partitions -- every rank holds the whole cache, 2 copies in all.
  NB  pp=8 splits 78 layers; attention layers per stage: 10,10,10,10,10,10,9,9
      a session must fit every stage, so the largest one (1.3 GiB) caps the instance
  hbm/gpu   = 140 GiB x 0.90 = 126.0 GiB  (16 GPU = 2.0 TiB/inst)
  per rank  = that - 44.0 GiB weights (703.7 GiB / 16) = 82.0 GiB free
  resident  = 82.0 GiB / 1.3 GiB largest stage = 63/instance (3.94/GPU)
  instances = ceil(1,000 resident / 63) = 16  ->  256 GPU, 32 nodes
  dram      = nodes x 2048 GiB x 0.80

LOAD
  total       20,000 sessions    196.1 TiB   2.40 B tok
  resident     1,000 sessions     19.6 TiB   120.0 M tok   (5.0%)

TIERS
  tier        sessions    capacity   note
  --------- ---------- -----------   ------------------------
  HBM            1,000    20.5 TiB   16 inst x 16 GPU (tp2 x pp8) = 256 GPU
  DRAM           5,220    51.2 TiB   packaged with 32 nodes

RESULT
  256 GPU (32 nodes x 8) to hold 1,000 sessions' KV resident in HBM
  fleet DRAM holds 5,220 of 20,000 sessions (26%)
  storage needed for the other 14,780: 144.9 TiB

\end{minted}

\subsection{Nemotron-3-Ultra-550B-A55B-NVFP4}
\label{appendix:nemotron}

\begin{minted}{text}
==============================================================
 nvidia/NVIDIA-Nemotron-3-Ultra-550B-A55B-NVFP4  @ 120,000 tok  |  KV bf16  |  GQA
==============================================================

PER-SESSION STATE   (hybrid: 12 of 108 layers hold KV, 48 are mamba)
  attention    12.00 KiB/token x 120,000 tok =   1.4 GiB   grows with context
  mamba         8.11 MiB/layer x 48 layers   =   389 MiB   fixed, any context
  live       1 state + that KV               =   1.8 GiB   22% fixed
  offload    1 state (retention 0)           =   1.8 GiB   the floor
  equal at 33,200 tok -- below that, shortening context saves less than proportionally

MODEL  (one instance = one model, sharded over tp x pp GPUs)
  tp=2 x pp=4 (auto: fewest GPUs for 1,000 resident, pp<=8)
  NB  pp=4 splits 108 layers; attention layers per stage: 3,3,3,3
      a session must fit every stage, so the largest one (224 MiB) caps the instance
  hbm/gpu   = 140 GiB x 0.90 = 126.0 GiB  (8 GPU = 1008.0 GiB/inst)
  per rank  = that - 41.0 GiB weights (328.1 GiB / 8) = 85.0 GiB free
  resident  = 85.0 GiB / 224 MiB largest stage = 387/instance (48.38/GPU)
  instances = ceil(1,000 resident / 387) = 3  ->  24 GPU, 3 nodes
  dram      = nodes x 2048 GiB x 0.80

LOAD
  total       20,000 sessions     34.2 TiB   2.40 B tok
  resident     1,000 sessions      1.7 TiB   120.0 M tok   (5.0%)

TIERS
  tier        sessions    capacity   note
  --------- ---------- -----------   ------------------------
  HBM            1,000     2.0 TiB   3 inst x 8 GPU (tp2 x pp4) = 24 GPU
  DRAM           2,803     4.8 TiB   packaged with 3 nodes

RESULT
  24 GPU (3 nodes x 8) to hold 1,000 sessions' KV resident in HBM
  fleet DRAM holds 2,803 of 20,000 sessions (14%)
  storage needed for the other 17,197: 29.4 TiB

\end{minted}

Note that Nemotron was run with single fixed checkpoint for its Mamba-2 state.

\section{Mamba Checkpoint Retention}
\label{appendix:mamba_grid}

A hybrid model keeps a fixed recurrent state for its mamba layers instead of a KV Cache that grows with
sequence length, so only its attention layers account for per-token state. 
The space saving benefit of the recurrent layers add back depends on how many prior states the deployment retains, and that is a policy choice of the inference platform.

\subsection{Derivation of the State Grid}

A recurrent state is a single fixed-size snapshot valid at exactly one token position, not a per-token
tensor that can be truncated anywhere. The positions at which one may be taken therefore form a fixed
grid, and a resuming sequence can only re-enter at a grid position it has a saved state for.

vLLM does not expose the checkpoint spacing as a setting.
It sizes one mamba state page to fit one
attention block page so that the recurrent and attention layers can share a single paged allocator \autocite{vllm_hybrid_blog}:

\begin{minted}{python}
mamba_page  = state_bytes_per_layer / tp
kv_per_rank = max(1, num_key_value_heads // tp)
attn_page   = 2 * kv_per_rank * head_dim * dtype_bytes   # per token

states      = ceil(mamba_page / attn_page)
chunk       = lcm(mamba_chunk_size, kernel_block_alignment)
grid_tokens = chunk * ceil(states / chunk)
\end{minted}

For Nemotron-3-Ultra, \texttt{state\_bytes\_per\_layer} is fixed by its mamba geometry, 256 heads of
head dimension 64 over a 128 wide SSM state, while the attention side contributes two KV heads of
head dimension 128. With \texttt{mamba\_chunk\_size} at 128 and a kernel block alignment of 16, the
grid is:

\begin{tabular}{|l|l|l|l|l|}
\hline
\rowcolor[HTML]{C0C0C0}
$tp$        & 1     & 2     & 4     & 8     \\ \hline
grid tokens & 8,320 & 8,320 & 4,224 & 2,176 \\ \hline
\end{tabular}

Both pages shard with tensor parallelism, but at different rates, which is why the grid is not monotone in
$tp$. The mamba page shrinks with every increase in $tp$, while the attention page stops shrinking once each
rank holds a single KV head. Nemotron-3-Ultra has two KV heads, so from $tp=1$ to $tp=2$ halving the mamba
page is exactly offset by halving the attention page and the grid does not move; beyond that the attention
page is pinned at one head and the grid grows finer.

\subsection{How Many Checkpoints the Engine Writes}

Two modes determine how many of the grid positions actually receive a state.

The \emph{dense} mode writes a state at every grid position a prefill crosses and by default retains all of
them. This is the ceiling, and it will likely overshoot the memory a deployment is willing to dedicate to
recurrent state. A retention interval thins that set to one state per segment. The interval must itself be a
multiple of the block size, so a thinned set remains a subset of the same grid; for Nemotron at $tp=2$ the
legal intervals are 8,320, 16,640, 24,960, and 33,280 tokens.

The \emph{align} mode instead keeps a single rolling state per sequence and makes it durable only when a
scheduler step happens to end on a grid position \autocite{vllm_apc_docs}. Its count therefore depends on how
the workload is scheduled rather than on the grid alone: sessions that append very few tokens per step
eventually end a step on every grid position and converge on the dense count, while sessions driven by a few
large agentic steps or by human interaction produce far fewer.

It is worth noting how coarse the grid already is relative to a turn. Against the P50 append of 857 tokens in
the TraceLab characterization \autocite{tracelab}---or the even smaller P50 of 252 output tokens---Nemotron's
8,320 token grid at $tp=2$ is nearly ten turns wide. Dense retention amounts to roughly one state every ten
turns, not one per turn.

\subsection{Prefix Junctions}

vLLM detects shared prefix junctions by comparing the number of matched KV tokens against the token boundary
of the most recent mamba checkpoint. A significant excess of matched KV tokens indicates that the sequence has
diverged, which requires replaying from the previous checkpoint, marking the divergence point as a junction,
and taking another checkpoint there.

\subsection{What Bounds Retention}

Eviction policy determines which mamba checkpoints remain available under memory pressure.
A checkpoint's value depends on two competing considerations. 
First, it is more likely to be reused when it is recent, since active sessions are the ones most likely to resume. Second, it is more valuable when it represents a long stretch of prior context, because a hit avoids replaying every token before that point.
These goals do not necessarily align: two checkpoints occupy the same memory, but one may represent only a few thousand prior tokens while another stands in for a much longer sequence.
Because recurrent state has fixed size regardless of sequence length, the latter can save substantially more prefill computation.

Marconi scores candidate entries on exactly this basis, weighing recency together with the compute a hit
would save relative to the memory the entry occupies \autocite{marconi}. A policy of that kind admits and
retains selectively, which is why it is unreasonable to assume every prior mamba state survives under memory
pressure, and why the dense regime is a ceiling rather than an expectation.

An external storage system could retain all of them, but the return diminishes. A cache hit resumes from
exactly one checkpoint rather than replaying a chain of them, so an additional state is worth only the
recomputation it saves between itself and the next one. More states provide closer entry points for a
resuming session, rollback points for replaying one, and coverage of the divergence points where two sessions
share a prefix and then branch. Dense retention on Nemotron's 8,320 token grid bounds the replay after a hit
at 8,319 tokens, while thinning to one state per 33,280 tokens raises that bound to 33,279.
\end{appendices}

\end{document}